%% file: main.tex
\documentclass{article}

\usepackage{arxiv}

\usepackage{amsmath,amssymb,amsfonts}
\usepackage{algorithm}
\usepackage[noend]{algpseudocode}
\usepackage{graphicx}
\usepackage{textcomp}
\usepackage{booktabs}
\usepackage{multirow}
\usepackage{xcolor}
\usepackage{hyperref}
\usepackage{subcaption}
\usepackage{cite}
\usepackage{url}
\usepackage{tikz}
\usetikzlibrary{tikzmark}
\usepackage{tcolorbox}
\usepackage{listings}
\usepackage{tabularx}
\usepackage{array}
\usepackage[none]{hyphenat}
\usepackage{wrapfig}

\definecolor{lstkw}{HTML}{1F3A93}
\definecolor{lstcm}{HTML}{1B5E20}
\definecolor{lstmpi}{HTML}{8B1A1A}
\definecolor{lstbg}{HTML}{F5F7FB}
\definecolor{lstrule}{HTML}{1F3A93}
\lstdefinestyle{pyramid}{
  language=C++,
  basicstyle=\fontsize{6.4}{7.7}\selectfont\ttfamily,
  columns=fixed, basewidth={0.61em,0.61em}, keepspaces=true,
  keywordstyle=\bfseries\color{lstkw},
  morekeywords={auto,nullptr},
  emph={MPI_Gatherv,MPI_Scatterv,MPI_BYTE,MPI_COMM_WORLD},
  emphstyle=\bfseries\color{lstmpi},
  commentstyle=\itshape\color{lstcm},
  stringstyle=\color{lstmpi},
  numbers=left, numberstyle=\tiny\ttfamily\color{black}, numbersep=5pt,
  xleftmargin=1.5em, framexleftmargin=1.3em,
  frame=tb, framerule=0.8pt, rulecolor=\color{lstrule},
  backgroundcolor=\color{lstbg},
  aboveskip=4pt, belowskip=2pt, abovecaptionskip=2pt, belowcaptionskip=3pt,
  tabsize=4, showstringspaces=false, breaklines=false,
}

\definecolor{phase1color}{RGB}{225, 245, 238}   
\definecolor{phase2color}{RGB}{238, 237, 254}  
\definecolor{phase3color}{RGB}{230, 241, 251}   

\newcommand*\circled[1]{%
  \tikz[baseline=(X.base)]{
    \node[draw, circle, fill=black, text=white, inner sep=0.5pt, minimum size=0.8em] (X) {\scriptsize\textbf{#1}};
  }%
}

\newcommand{\pyr}{\textsc{Pyramid}}

\newcommand{\m}{$\mathcal{M}$}
\newcommand{\gc}{$\mathcal{GC}$}
\newcommand{\mm}{$\mathcal{MM}$}

\renewcommand{\textcolor}[2]{#2}

\title{\textsc{Pyramid}: Progressive DPU-Offloaded Combinatorial Optimization on Dynamic Graphs}

\author{
\textbf{Prajjwal Nijhara} \quad
\textbf{Neha Sharma} \quad
\textbf{Dip Sankar Banerjee} \\
Department of Computer Science and Engineering\\
Indian Institute of Technology Jodhpur\\
Karwar, Rajasthan, India\\
\texttt{\{d23cse005, m24cse014, dipsankarb\}@iitj.ac.in}
}

\begin{document}
\maketitle

\begin{abstract}
Combinatorial optimization problems on dynamic graphs, such as Maximal Independent Set (\m), Graph Coloring (\gc), and Maximal Matching (\mm), demand continuous solution maintenance under large batch updates. Static recomputation is prohibitively expensive, and existing batch-parallel pipelines underutilize the host CPU as inter-phase dependencies force each batch to stall until its predecessor completes. Recent advances in heterogeneous computing have shown that offloading memory-intensive computations to co-processors reduces host cycles and improves throughput. Data Processing Units (DPUs), originally deployed as SmartNICs, have emerged as compelling HPC offloading targets due to their independent memory space and PCIe-attached execution, making them a natural fit for the memory-bound phases of batch-dynamic maintenance pipelines. We present \pyr, a progressive DPU offloading framework for combinatorial optimization on dynamic graphs that decomposes the maintenance pipeline into offloadable units and establishes a cross-device pipeline where one batch's DPU execution overlaps with the next batch's CPU preparation. We evaluate \pyr\ on 10 real-world graphs with up to 1.8 billion edges on a DPU-equipped server. On batch-dynamic instances of \m, \mm, and \gc, \pyr\ achieves speedups of $9.8\times$, $5.3\times$, and $5.4\times$, respectively, over CPU-only baselines, sustains up to \textbf{49.7\%} pipeline overlap, and improves host CPU utilization from 25.4\% to 82.5\% on average. Across 4 worker nodes with per-node DPU offloading, \pyr\ recovers solution quality within 2.62\% of the static baseline on average with a peak speedup of $3.82\times$.
\end{abstract}


\input{text/01-intro}
\input{text/02-background}

\input{text/03-methodology}

\input{text/04-evaluation}
\input{text/05-conclusion}

\bibliographystyle{IEEEtran}
\bibliography{refs}

\end{document}

%% file: text/01-intro.tex
\section{Introduction}
\label{sec:intro}
Dynamic graphs are graph networks that evolve continuously through the insertion and deletion of edges and vertices. Applications in fraud detection, social network analysis, and resource scheduling generate edge updates at high rates, requiring systems to continuously maintain combinatorial graph properties such as Maximal Independent Set (\m), Maximal Matching (\mm), and Graph Coloring (\gc) under constant change~\cite{hanauer2022recent}. Two primary strategies exist for processing these updates. \textit{Incremental approaches}~\cite{assadi2018fully, behnezhad2019fully} handle each update individually, ensuring correctness but offering limited parallelism under high update rates. \textit{Batch-dynamic approaches}~\cite{dhulipala2020parallel} group updates into batches for concurrent processing, enabling higher throughput on large graphs, but concurrent execution over overlapping neighborhoods introduces \textbf{race conditions} that compromise solution accuracy. Existing approaches resolve this either through \textbf{atomic operations}~\cite{khanda2022parallel} that serialize conflicting accesses, or through \textbf{race dependency serialization} that enforces sequential inter-phase dependencies, both of which impose correctness overhead that leaves the \textbf{host CPU severely underutilized} and stalls the batch-dynamic pipeline.

The core challenge in batch-dynamic combinatorial optimization is not only about processing updates quickly in isolation, but also simultaneously balancing \circled{1}~\textbf{runtime efficiency}, \circled{2}~\textbf{solution accuracy}, and \circled{3}~\textbf{host CPU utilization} across the maintenance pipeline. Existing approaches address these objectives only partially. Theoretical dynamic algorithms establish strong correctness guarantees but are inherently sequential, offering no meaningful parallelism and consequently poor CPU utilization under high update rates~\cite{assadi2018fully, behnezhad2019fully}. Parallel batch-dynamic frameworks~\cite{dhulipala2020parallel} enable concurrent update processing but rely on synchronization barriers that limit scalability. Practical batch-parallel implementations~\cite{dhulipala2020parallel} restore accuracy through race dependency serialization by first identifying the possible race-causing updates and then processing them sequentially, but the resulting inter-phase sequential dependencies stall the host between phases, leaving CPU cores idle. Atomic-guarded approaches~\cite{khanda2022parallel} restore correctness through serialized writes but reintroduce the runtime overhead that batch parallelism was designed to eliminate. Achieving all three objectives simultaneously requires exploiting heterogeneous compute resources beyond the host CPU, a capability that remains unaddressed in existing batch-dynamic frameworks.

\subsection{Motivation and Challenges}

\begin{wrapfigure}{r}{0.52\columnwidth}\centering
\includegraphics[width=0.5\columnwidth]{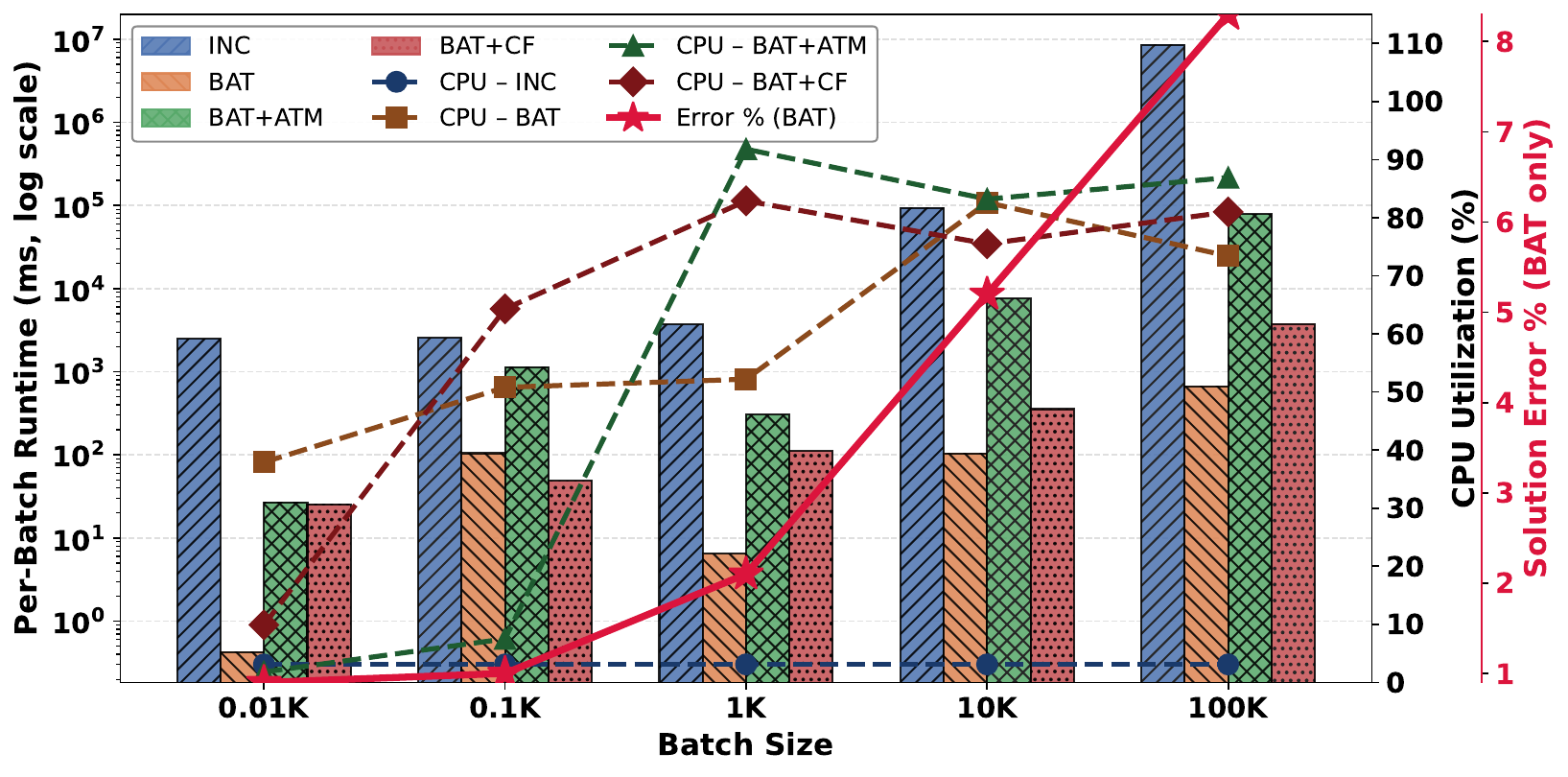}
\caption{Runtime and maximum CPU utilization of dynamic \m\ algorithms on increasing batch sizes.}
\label{fig:cpu_bottleneck}
\end{wrapfigure}

To better understand the limitations of existing batch-dynamic maintenance strategies for combinatorial optimization, we profile four representative \m~maintenance approaches on \texttt{soc-LiveJournal}~\cite{tamu-mtx} across batch sizes ranging from 10 to 100K, measuring per-batch runtime, solution accuracy, and CPU utilization. We implement the state-of-the-art incremental (\textsc{Inc})~\cite{nijhara2025pdp} and batch-parallel (\textsc{Bat})~\cite{nijhara2025pdp} baselines for dynamic \m\ on multi-core CPUs. Since \textsc{Bat} suffers from races across overlapping neighborhoods, we additionally implement two race-free variants: \textsc{Bat+Atm}, which relies on atomic (\textsc{Atm}) synchronization, and \textsc{Bat+CF}, which serializes conflicting (\textsc{CF}) updates through race dependency resolution. As shown in Figure~\ref{fig:cpu_bottleneck}, no approach simultaneously satisfies all three objectives. \textsc{Bat} achieves the lowest runtime (686.34\,ms at batch size 100K) but incurs an 8.62\% solution error. \textsc{Bat+Atm} and \textsc{Bat+CF} eliminate this error, but increase runtime by $118.3\times$ and $5.6\times$, respectively. CPU utilization exposes a further limitation: \textsc{Inc} reaches only 3.1\% utilization due to its sequential execution, while \textsc{Bat+Atm} and \textsc{Bat+CF} drop to 1.8\% and 9.9\% respectively for small batches, indicating that synchronization overhead leaves available parallelism underutilized.

Modern servers are increasingly equipped with \textbf{Data Processing Units (DPUs)}, such as the NVIDIA BlueField-2~\cite{nvidia_bf2}, which integrate programmable ARM cores with dedicated memory. Originally designed for network function offloading, DPUs have recently emerged as general-purpose compute offloading engines for HPC workloads~\cite{kashyap2025understanding, jain2022dpu, sandia2022dpu}, reducing host cycles and improving throughput. We discuss DPU architecture in detail in Section~\ref{ssec:sys_prelims}. 

The availability of such heterogeneous CPU-DPU systems and the identified limitations of existing batch-dynamic approaches motivate us to ask the following questions:

\begin{itemize}
    \item[\textbf{Q1}] \textit{How can combinatorial optimization be maintained accurately and efficiently under large updates on dynamic graphs?}
    \item[\textbf{Q2}] \textit{How can host CPU utilization be increased by finding and offloading memory-intensive tasks to DPU across concurrent batch updates?}
    \item[\textbf{Q3}] \textit{Can DPU offloading eliminate the sequential bottleneck imposed by race dependency serialization?}
\end{itemize}

\subsection{Contributions}
To answer these questions, we propose \pyr, a progressive DPU offloading framework for combinatorial optimization on dynamic graphs that establishes a cross-device pipeline in which race dependency resolution on the DPU overlaps with combinatorial property update on the CPU. Our key contributions are: \textbf{(1)} We decompose the batch-dynamic maintenance pipeline into three progressive offloading configurations of increasing scope: \textit{Partial Race Dependency Serialization Offload}, where the DPU handles only neighborhood discovery; \textit{Full Race Dependency Serialization Offload}, where the DPU handles complete race dependency serialization; and \textit{Full Pipeline Offload}, where the DPU owns the entire maintenance pipeline, reducing the CPU to batch preparation alone. \textbf{(2)} We present a distributed multi-node extension with per-node DPU offloading and iterative boundary conflict resolution, validating horizontal scalability across heterogeneous CPU-DPU clusters. \textbf{(3)} We demonstrate average speedups of $9.8\times$, $5.3\times$, and $5.4\times$ on \m, \mm, and \gc\ respectively, up to \textbf{49.7\%} pipeline overlap, host CPU utilization improving from 25.4\% to 82.5\%, and across 4 worker nodes in a distributed setting, solution quality within 2.62\% of the static baseline on average with a peak speedup of $3.82\times$.  Our source code is available at: \href{https://github.com/SPADE-IITJ/PYRAMID}{\textcolor{violet}{https://github.com/SPADE-IITJ/PYRAMID}}

%% file: text/02-background.tex
\section{Background}

\subsection{Related Work}
Maintaining combinatorial properties on dynamic graphs has been approached through two primary execution models. \textit{Incremental approaches}~\cite{assadi2018fully, behnezhad2019fully, baswana2015fully, fengRisGraphRealTimeStreaming2021, mariappanDZiGSparsityawareIncremental2021, voraKickStarterFastAccurate2017} process updates one at a time, ensuring correctness but offering limited parallelism under high update rates. \textit{Batch-dynamic approaches}~\cite{dhulipala2020parallel} group updates into batches for concurrent processing, achieving higher throughput but introducing race conditions over overlapping neighborhoods. To restore correctness, atomic-guarded execution~\cite{khanda2022parallel} serializes conflicting accesses at the cost of runtime, while race dependency serialization groups overlapping updates into independent regions at the cost of CPU utilization. SAGA's state-aware execution~\cite{prajapati2026saga} extends this maintenance across distributed multi-CPU clusters, yet still relies solely on host CPUs. Across these CPU-only approaches, a gain in one of runtime, accuracy, or CPU utilization comes at the expense of another.

DPUs have emerged as compelling offloading targets for HPC workloads~\cite{wei2023smartnic, kashyap2025understanding, lee2026mammoth}. Jain et al.~\cite{jain2022dpu} demonstrated CPU-DPU pipeline overlap for deep learning training phases, achieving up to 17.5\% improvement in training time. In the database domain, Giouroukis et al.~\cite{giouroukis2025analyzing} explored DPU-based data processing offloading, which recent work extends to approximate nearest neighbor search and vector search~\cite{bhoria2026ann, kim2026vex}. For static graph analytics, the SODA framework~\cite{soda2024smartnic} demonstrated SmartNIC offloading for BFS, SSSP, and PageRank, achieving up to 7.9$\times$ speedup over node-local SSD. However, DPU offloading for dynamic graph algorithms, where combinatorial properties must be maintained after each evolving batch, remains entirely unexplored.

\subsection{Preliminaries}
\label{sec:prelims}

\subsubsection{Algorithmic Preliminaries}
Let $G = (V, E)$ be an undirected graph that evolves through insertions and deletions of edges and vertices. Updates arrive as a sequence of batches $\{\Delta_t\}_{t=1}^{\infty}$, where each batch $\Delta_t = \Delta_t^+ \cup \Delta_t^-$ consists of edge insertions $\Delta_t^+$ and deletions $\Delta_t^-$. Given a valid solution $S$ of $G_t$, the goal is to compute a valid solution $S'$ of $G_{t+1} = (V, E_t \oplus \Delta_t)$ without full recomputation. Dynamic graph problems fall into three classes~\cite{hanauer2022recent}: \textbf{(1)} those with local violations resolvable through neighborhood inspection, \textbf{(2)} those requiring global recomputation, and \textbf{(3)} those with cascading propagation behavior.


\begin{table}[h]
\centering
\caption{\textbf{Violation cases for \m~\cite{assadi2018fully}, \gc~\cite{khanda2022parallel}, and \mm~\cite{baswana2015fully} under dynamic updates ($+$ insertion, $-$ deletion).}}
\label{tab:violations}
\small
\setlength{\tabcolsep}{2.5pt}
\begin{tabularx}{\columnwidth}{@{}c c l l >{\raggedright\arraybackslash}X@{}}
\toprule
 & \textbf{Case} & \textbf{Condition} & \textbf{Violation} & \textbf{Action} \\
\midrule
\multirow{3}{*}{\m}
 & \circled{A}\,$+$ & $u,v \in \mathcal{M}$ & Independence & Evict one, re-check neighbors \\
 & \circled{B}\,$-$ & Adjacent to $\mathcal{M}$ & Maximality & Blocked neighbor may join \\
 & \circled{C}\,$-$ & $v \in \mathcal{M}$ & Maximality & Re-check neighbors \\
\midrule
\multirow{3}{*}{\gc}
 & \circled{A}\,$+$ & $c(u) = c(v)$ & Color conflict & Recolor one endpoint \\
 & \circled{B}\,$-$ & $c(u) \neq c(v)$ & None & Color reuse possible \\
 & \circled{C}\,$-$ & Vertex removed & None & Color freed \\
\midrule
\multirow{4}{*}{\mm}
 & \circled{A}\,$+$ & $u,v$ unmatched & Maximality & Add $(u,v)$ to \mm \\
 & \circled{B}\,$-$ & $(u,v) \in$ \mm & Both unmatched & Search for rematch \\
 & \circled{C}\,$-$ & Vertex $\in$ \mm & Partner unmatched & Find new match \\
 & \circled{D}\,$+$ & Unmatched neighbors & Opportunity & Explore new match \\
\bottomrule
\end{tabularx}
\end{table}

\pyr\ targets the first class, implementing three fundamental combinatorial algorithms~\cite{simon1990approximate}: Maximal Independent Set (\m), Maximal Matching (\mm), and Graph Coloring (\gc), widely used in resource allocation, scheduling, and assignment. All three exhibit neighborhood-bounded violations under dynamic updates, as summarized in Table~\ref{tab:violations}: in \m, updates trigger local maximality violations resolved through neighbor exclusion; in \gc, updates introduce neighborhood-level constraint conflicts requiring local recoloring; and in \mm, updates induce pairwise feasibility violations between adjacent vertices. Problems with inherently global or cascading update behavior fall outside the current scope.

For any edge $(u, v) \in \Delta_t$, the \textbf{affected neighborhood} $\mathcal{N}_k(u, v) = \{w \in V : d(w, u) \leq k \vee d(w, v) \leq k\}$ captures vertices within $k$ hops of either endpoint where violations may arise. Edges with overlapping affected neighborhoods cannot be processed independently without risking race conditions. \textbf{Race dependency serialization (RDS)} groups such edges into maximal \textbf{conflict-free regions} $\mathcal{C}$, within which updates are serialized to preserve correctness, while regions with disjoint neighborhoods execute concurrently. This phase, comprising affected neighborhood discovery and conflict-free region formation, is the computational bottleneck that \pyr\ targets through progressive DPU offloading.

\subsubsection{Systems Preliminaries}
\label{ssec:sys_prelims}

\begin{wrapfigure}{l}{0.52\columnwidth}\centering
    \centering
    \includegraphics[width=0.8\linewidth]{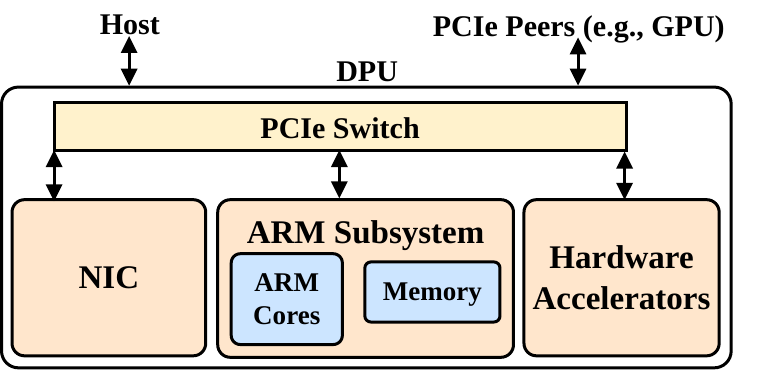}
    \caption{Typical architecture of DPU.}
    \label{fig:dpu_arch}
\end{wrapfigure}

A Data Processing Unit (DPU) is a programmable SoC that executes workloads independently from the host CPU without sharing memory bandwidth or cache hierarchy~\cite{nvidia_bf2}. As illustrated in Figure~\ref{fig:dpu_arch}, a typical DPU comprises four key components: (1) a \textbf{PCIe switch} enabling host memory access via DMA and peer-to-peer communication with devices such as GPUs; (2) a \textbf{high-speed network interface} managing network traffic at hundreds of Gbps; (3) a \textbf{CPU subsystem} integrating energy-efficient ARM processors with independent onboard DDR4 memory; and (4) \textbf{hardware accelerators} dedicated to encryption, compression, and storage services. 

Originally deployed for network function offloading, DPUs are increasingly used to accelerate data-centric HPC workloads~\cite{jain2022dpu, soda2024smartnic} by migrating memory-intensive tasks off the host. The key insight enabling DPU offloading for batch-dynamic combinatorial optimization is a fundamental \textbf{workload asymmetry}: the RDS phase is \textit{memory-bound} and \textit{read-only}, while the property update phase is \textit{compute-light} and \textit{write-intensive}. The DPU's separate memory space isolates the memory-bound phases from host bandwidth contention, while its independent execution enables the CPU to concurrently process the lightweight property update for the previous batch, achieving temporal overlap that is structurally impossible on a CPU-only system.

%% file: text/03-methodology.tex
\section{\pyr\ Framework}
\label{sec:framework}

\begin{wrapfigure}{r}{0.52\columnwidth}\centering
\centering
\includegraphics[width=\linewidth]{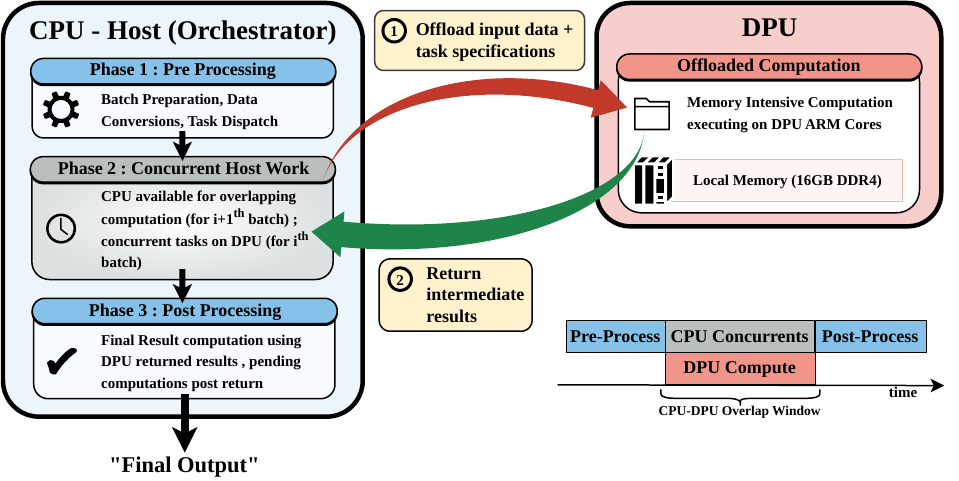}
\caption{CPU-DPU offloading model.}
\label{fig:cpu_dpu_model}
\end{wrapfigure}

\subsection{Overview}
\label{sec:overview}

As established in Section~\ref{sec:intro}, \textsc{Bat+CF} achieves accurate combinatorial optimization solutions through RDS, but its sequential inter-phase dependencies leave the host CPU severely underutilized. DPUs offer a separate memory space and independent PCIe-attached execution, making them a natural fit for the memory-bound phases of this pipeline. \pyr\ bridges these two observations by systematically migrating the computational phases of \textsc{Bat+CF} from the host CPU to an NVIDIA BlueField-2 DPU, thereby establishing a cross-device pipeline in which DPU-side processing of one batch overlaps with CPU-side processing of the previous batch. Figure~\ref{fig:cpu_dpu_model} illustrates this general execution model: the host CPU orchestrates the pipeline across three stages, pre-processing dispatches the RDS kernel to the DPU, concurrent host work executes CPU-side phases while the DPU processes the current batch, and post-processing assembles the final result from DPU-returned intermediate data. The host keeps the primary graph and the DPU a replica $\hat{G}$, synchronized through a payload piggybacked on each dispatch. While the DPU processes batch $i$, the host prepares batch $i{+}1$ and finishes batch $i{-}1$.

\subsection{Dynamic Graph Maintenance Algorithm}
\label{sec:baseline}
We identify that \textsc{Bat+CF} decomposes naturally into three structurally distinct phases, each operating on different parts of the graph and solution state. Algorithm~\ref{alg:maintenance} presents the batch-dynamic combinatorial maintenance procedure that forms the computational backbone of \pyr. The algorithm is generic across \m, \mm, and \gc: Phases 1 (Lines~\textcolor{blue}{2--3) and 2 (Lines~4--12)} are entirely problem-agnostic, operating solely on the graph structure, while Phase 3 (Lines~\textcolor{blue}{13--16}) applies problem-specific update rules derived from Table~\ref{tab:violations} through the function $\phi_P(S, G', u, v)$. Phase 1 traverses adjacency lists with minimal arithmetic intensity and Phase 2 performs repeated set-overlap checks over the same neighborhood structures, suggesting memory-bound, read-only behavior, while Phase 3 performs a bounded number of read-write operations per region, suggesting compute-light, write-intensive behavior. We treat these as hypotheses to be validated empirically before using them to motivate \pyr's offloading boundary.

\begin{algorithm}
\caption{Dynamic Combinatorial Graph Maintenance}
\label{alg:maintenance}

\begin{tcolorbox}[colback=white, colframe=white, boxrule=0pt, leftrule=0pt,
left=0pt, right=2pt, top=0pt, bottom=0pt, enlarge top by=-2pt, enlarge bottom by=-2pt]
\begin{algorithmic}[1]
\scriptsize
\Require $G = (V, E)$, solution $S$, batch $\Delta = \Delta^+ \cup \Delta^-$
\Ensure $S'$: valid solution of $G' = (V, E \oplus \Delta)$
\State $G' \leftarrow (V,\; (E \setminus \Delta^-) \cup \Delta^+)$ \Comment{Apply batch to graph}
\algstore{pyramidsave}
\end{algorithmic}
\end{tcolorbox}

\begin{tcolorbox}[colback=phase1color, colframe=phase1color, boxrule=0pt, leftrule=0pt,
left=0pt, right=2pt, top=0pt, bottom=0pt, enlarge top by=-2pt, enlarge bottom by=-2pt]
\begin{algorithmic}[1]
\scriptsize
\algrestore{pyramidsave}
\ForAll{$(u, v) \in \Delta$ \textbf{in parallel}} \Comment{\textbf{Phase 1: Neighborhood Discovery}}
    \State $\mathcal{N}_k(u,v) \leftarrow \{w \in V : d_{G'}(w,u) \leq k \;\vee\; d_{G'}(w,v) \leq k\}$
\EndFor
\algstore{pyramidsave}
\end{algorithmic}
\end{tcolorbox}

\begin{tcolorbox}[colback=phase2color, colframe=phase2color, boxrule=0pt, leftrule=0pt,
left=0pt, right=2pt, top=0pt, bottom=0pt, enlarge top by=-2pt, enlarge bottom by=-2pt]
\begin{algorithmic}[1]
\scriptsize
\algrestore{pyramidsave}
\State $\mathcal{R} \leftarrow \emptyset$ \Comment{\textbf{Phase 2: Conflict Region Formation}}
\ForAll{$(u, v) \in \Delta$ \textbf{in parallel}}
    \State $\mathcal{O} \leftarrow \{\mathcal{C}_i \in \mathcal{R} : \mathcal{N}_k(u,v) \cap \mathcal{C}_i \neq \emptyset\}$
    \If{$\mathcal{O} = \emptyset$}
        \State $\mathcal{R} \leftarrow \mathcal{R} \cup \{\{(u,v)\}\}$
    \Else
        \State $\mathcal{C}^* \leftarrow \arg\max_{\mathcal{C}_i \in \mathcal{O}} |\mathcal{C}_i|$
        \State $\mathcal{C}^* \leftarrow \mathcal{C}^* \cup \{(u,v)\} \cup \bigcup_{\mathcal{C}_i \in \mathcal{O} \setminus \{\mathcal{C}^*\}} \mathcal{C}_i$
        \State $\mathcal{R} \leftarrow (\mathcal{R} \setminus \mathcal{O}) \cup \{\mathcal{C}^*\}$
    \EndIf
\EndFor
\algstore{pyramidsave}
\end{algorithmic}
\end{tcolorbox}

\begin{tcolorbox}[colback=phase3color, colframe=phase3color, boxrule=0pt, leftrule=0pt,
left=0pt, right=2pt, top=0pt, bottom=0pt, enlarge top by=-2pt, enlarge bottom by=-2pt]
\begin{algorithmic}[1]
\scriptsize
\algrestore{pyramidsave}
\ForAll{$\mathcal{C}_i \in \mathcal{R}$ \textbf{in parallel}} \Comment{\textbf{Phase 3: Property Update}}
    \ForAll{$(u,v) \in \mathcal{C}_i$ \textbf{sequentially}}
        \State $S \leftarrow \phi_P(S,\; G',\; u,\; v), \quad P \in \{\mathcal{M},\; \mathcal{MM},\; \mathcal{GC}\}$
    \EndFor
\EndFor
\State $S' \leftarrow S$
\end{algorithmic}
\end{tcolorbox}
\end{algorithm}

We now illustrate \textcolor{blue}{phases} concretely for \m. After Phase 1, a bounded-depth parallel BFS, two edges $(u,v),(u',v') \in \Delta$ whose neighborhoods satisfy $\mathcal{N}_k(u,v) \cap \mathcal{N}_k(u',v') \neq \emptyset$ cannot be processed concurrently in Phase 3, as both may attempt to modify the membership of a shared vertex $w$, inducing a race condition. Phase 2 resolves this by partitioning $\Delta$ into maximal conflict-free regions $\mathcal{R} = \{\mathcal{C}_1, \mathcal{C}_2, \ldots\}$ such that $\forall\, \mathcal{C}_i \neq \mathcal{C}_j \in \mathcal{R}$, $\bigcup_{e \in \mathcal{C}_i} \mathcal{N}_k(e) \cap \bigcup_{e \in \mathcal{C}_j} \mathcal{N}_k(e) = \emptyset$, guaranteeing that Phase 3 can process all regions in parallel without synchronization. Within each region, updates are applied sequentially. For \m, consider an insertion $(u,v) \in \Delta^+$ where $u \in S \wedge v \in S$: independence is violated and $S \leftarrow S \setminus \{\arg\min_{\pi}(u,v)\}$ under a fixed priority order $\pi$, propagating to the removed vertex's neighbors at distance 1, reaching distance 2 from the original edge. For a deletion $(u,v) \in \Delta^-$ where $u \in S$, if $\mathcal{N}_{G'}(v) \cap S = \emptyset$, then $S \leftarrow S \cup \{v\}$, again reaching distance 2. Since no \m\ violation propagates beyond 2 hops, $k=2$ is both necessary and sufficient, and the same propagation argument fixes $k=2$ uniformly for \mm\ and \gc.

\begin{wrapfigure}{r}{0.52\columnwidth}\centering
\centering
\includegraphics[width=\linewidth]{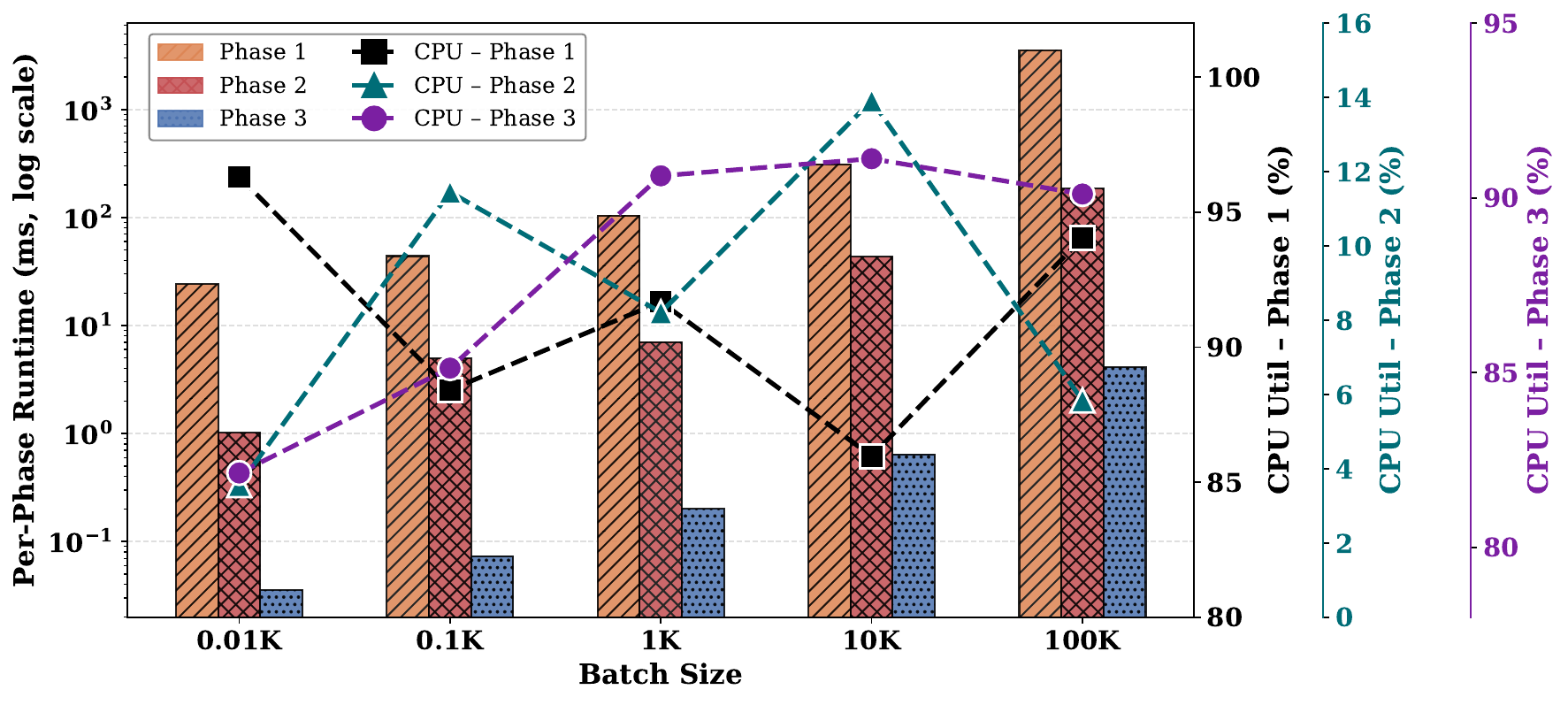}
\caption{Per-phase runtime (ms) and per-phase CPU utilization (\%) for \textsc{Bat+CF}.}
\label{fig:phase_profile}
\end{wrapfigure}

This concrete trace reveals a structural asymmetry across the three phases. Phase 1 traverses the graph adjacency structure outward from each batch edge to depth $k$ with minimal arithmetic intensity, Phase 2 repeats this access pattern while additionally requiring sequential conflict resolution during region merging, and Phase 3 restricts its working set to a single $\mathcal{C}_i$, requiring only constant reads and writes to $S$ per edge. To confirm this asymmetry, we profile each phase of \textsc{Bat+CF} independently on \texttt{soc-LiveJournal}~\cite{tamu-mtx} across batch sizes from 0.01K to 100K, as shown in Figure~\ref{fig:phase_profile}. CPU utilization is measured as the percentage of all 32 host threads active during each phase, sampled using \texttt{psutil} at 50\,ms intervals on a dedicated monitoring thread. At 100K, Phases 1 and 2 together account for 99.89\% of per-batch runtime (94.92\% and 4.97\%, respectively) against just 0.11\% for Phase 3, but the two dominant phases fail differently: Phase 1 sustains 93.75\% CPU utilization yet allocates an average of 17.9\,GB per batch in materialized per-edge neighborhood sets, revealing a memory-volume bottleneck despite being well-parallelized, while Phase 2 sustains only 4\% CPU utilization, revealing an inherently sequential bottleneck rather than a memory-bound one. Phase 3, in contrast, sustains 90.63\% CPU utilization with a negligible 216\,KB footprint, confirming it is compute-light and write-intensive. \textit{This empirical separation, rather than an architectural assumption, motivates offloading Phase 1 for its memory bandwidth demands, Phase 2 for its serial bottleneck, and retaining Phase 3 on the CPU in the configurations that follow.}

\subsection{\pyr's DPU Offload Pipeline}
\label{sec:offload_pipeline}


Having established that Phase 1 is memory-volume-bound, Phase 2 is sequentially bound, and Phase 3 is compute-light and write-intensive, it is imperative to establish whether these phases are independent across consecutive batches before considering them for offload. Let \textcolor{blue}{$G'_t$} denote the graph state after batch \textcolor{blue}{$B_t$} is applied (Line 1 of Algorithm~\ref{alg:maintenance}), and let \textcolor{blue}{$S_t$} denote the solution committed by \textcolor{blue}{$B_t$}'s Phase 3 (Line 16). Phase 1 of \textcolor{blue}{$B_{t+1}$} computes $\mathcal{N}_k(u,v)$ over \textcolor{blue}{$G'_{t+1}$} (Lines \textcolor{blue}{2--3}), which depends only on \textcolor{blue}{$G'_t$} and the incoming batch \textcolor{blue}{$\Delta_{t+1}$}, and not on \textcolor{blue}{$S_t$}; since \textcolor{blue}{$G'_t$} is finalized at Line 1 before \textcolor{blue}{$B_t$}'s Phase 3 even begins, Phases 1 and 2 of \textcolor{blue}{$B_{t+1}$} (Lines \textcolor{blue}{2--12}) can proceed independently of whether \textcolor{blue}{$B_t$}'s Phase 3 (Lines \textcolor{blue}{13--16}) has completed, with only Phase 3 of \textcolor{blue}{$B_{t+1}$} requiring \textcolor{blue}{$S_t$} to be committed first. This establishes that Phases 1 and 2 of \textcolor{blue}{$B_{t+1}$} and Phase 3 of \textcolor{blue}{$B_t$} are mutually independent and may execute concurrently on separate processors.

\begin{table}[htbp]
\footnotesize
\centering
\caption{Distribution across progressive offloading levels.}
\label{tab:offload_levels}
\begin{tabular}{lcccc}
\toprule
\textbf{Algorithm Step} & \textbf{CPU} & \textbf{Partial} & \textbf{Full} & \textbf{Full} \\
 & \textbf{Baseline} & \textbf{RDS} & \textbf{RDS} & \textbf{Pipeline} \\
\midrule
Pre-processing ($G'$)              & CPU & CPU              & CPU              & \textbf{DPU} \\
\midrule
Phase 1: Neighborhood Discovery    & CPU & \textbf{DPU}     & \textbf{DPU}     & \textbf{DPU} \\
Phase 2: Conflict Region Formation & CPU & CPU              & \textbf{DPU}     & \textbf{DPU} \\
Phase 3: Property Update           & CPU & CPU              & CPU              & \textbf{DPU} \\
\midrule
Graph Synchronization              & None & Bidirectional   & Bidirectional    & None \\
Pipeline Stages                    & 1    & 3               & 3                & 2    \\
\bottomrule
\end{tabular}
\end{table}

We now have two complementary findings regarding the computational intensity of each phase and their mutual independence across consecutive batches. Since the relative severity of memory volume, sequential bottlenecks, and DPU compute capacity varies with graph topology and batch size, no single offload boundary addresses all three constraints uniformly. We therefore hypothesize that \pyr\ should expose the offload boundary itself as a tunable design parameter rather than fixing it, and instantiate this through three progressively deeper configurations summarized in Table~\ref{tab:offload_levels}. The \textit{CPU Baseline} column corresponds to \textsc{Bat+CF} with no DPU involvement; \textit{Partial RDS} offloads only Phase 1 to the DPU, targeting its memory-volume bottleneck while keeping Phase 2 and Phase 3 on the host; \textit{Full RDS} additionally offloads Phase 2, removing the host's sequential bottleneck entirely; and \textit{Full Pipeline} offloads all three phases, giving the DPU sole ownership of the graph and eliminating synchronization.

\subsubsection{Partial RDS Offload}
\label{sec:partial_rds}
Phase 1 is the first candidate for offload since it accounts for the largest share of per-batch runtime and memory footprint (Section~\ref{sec:baseline}), while remaining read-only with respect to $G'$ and $S$. Algorithm~\ref{alg:partial_rds} formalizes the DPU-side procedure: the DPU maintains a replica $\hat{G}$ and, given the already-labeled batch \textcolor{blue}{$\Delta_t = \Delta_t^+ \cup \Delta_t^-$}, applies it to produce \textcolor{blue}{$\hat{G}_t$} (Line 1), then traverses $k$ hops from both endpoints of each edge in parallel (Line 2) using a versioned array $\text{ver}[\cdot]$ whose monotonically increasing \textcolor{blue}{counter $c$} avoids re-clearing the array between edges within the same batch (Lines 3--5). Per-edge membership is preserved by recording each edge's local affected set $L_i$ and returning it as a flat concatenated array $\text{affected}[\cdot]$ with segment boundaries $\text{aff\_counts}[\cdot]$ \textcolor{blue}{(Lines 6--9)}, so the host can recover $\mathcal{N}_k(u,v)$ for any edge individually. By the independence argument of Section~\ref{sec:offload_pipeline}, Phase 2 and Phase 3 of \textcolor{blue}{batch $t-1$} execute concurrently with this procedure for \textcolor{blue}{batch $t$} per Table~\ref{tab:offload_levels}, with the CPU forwarding edge mutations and membership changes to keep $\hat{G}$ consistent at cost proportional to \textcolor{blue}{$|\Delta_t|$}.



\begin{algorithm}[htbp]
\caption{Partial RDS: DPU-side procedure for batch \textcolor{blue}{$t$}}
\label{alg:partial_rds}
\scriptsize
\begin{algorithmic}[1]
\Require \textcolor{blue}{$\Delta_t = \Delta_t^+ \cup \Delta_t^-$}, replica \textcolor{blue}{$\hat{G}_{t-1}$}, persistent array $\text{ver}[\cdot]$, counter \textcolor{blue}{$c$}
\Ensure $\text{aff\_counts}[\cdot]$, $\text{affected}[\cdot]$
\State \textcolor{blue}{$\hat{G}_t \leftarrow (\hat V, (\hat E_{t-1} \setminus \Delta_t^-) \cup \Delta_t^+)$; \quad $c \leftarrow c+1$}
\ForAll{edge $i$, \textcolor{blue}{$(u_i,v_i) \in \Delta_t$} \textbf{in parallel}}
    \State $L_i \leftarrow \emptyset$
    \ForAll{$w$ within $k$ hops of $u_i$ or $v_i$ in \textcolor{blue}{$\hat{G}_t$}}
        \If{\textcolor{blue}{$\text{ver}[w] \neq c$}} \textcolor{blue}{$\text{ver}[w] \leftarrow c$} \EndIf \Comment{skip re-clearing}
        \State $L_i \leftarrow L_i \cup \{w\}$
    \EndFor
    \State $\text{aff\_counts}[i] \leftarrow |L_i|$
\EndFor
\State $\text{affected}[\cdot] \leftarrow$ concatenate $L_1, L_2, \ldots$ in edge order
\State \textbf{return} $\text{aff\_counts}[\cdot], \text{affected}[\cdot]$ to host
\end{algorithmic}
\end{algorithm}

\begin{algorithm}[htbp]
\caption{Full RDS: DPU-side procedure for batch \textcolor{blue}{$t$}}
\label{alg:full_rds}
\scriptsize
\begin{algorithmic}[1]
\Require $\text{aff\_counts}[\cdot], \text{affected}[\cdot]$ from 
Alg.~\ref{alg:partial_rds}; persistent map $\text{node\_to\_clust}[\cdot]$
\Ensure Region \textcolor{blue}{ID $R_t[i]$} for each edge \textcolor{blue}{$i \in \Delta_t$}
\State $\text{nextCid} \leftarrow$ current max region \textcolor{blue}{ID} $+ 1$ 
\Comment{persists across batches}
\ForAll{edge $i$ \textbf{in parallel, guarded by critical section on shared 
state}}
    \State $L_i \leftarrow$ segment of $\text{affected}[\cdot]$ given by 
    $\text{aff\_counts}[\cdot]$
    \State $\mathcal{O} \leftarrow \{\text{node\_to\_clust}[w] : w \in L_i,\ 
    \text{node\_to\_clust}[w] \neq -1\}$
    \If{$\mathcal{O} = \emptyset$}
        \State $\text{cid} \leftarrow \text{nextCid}\texttt{++}$
    \Else
        \State $\text{cid} \leftarrow \arg\max_{c \in \mathcal{O}} 
        |\mathcal{R}[c]|$
        \ForAll{$c \in \mathcal{O} \setminus \{\text{cid}\}$}
            \State merge region $c$ into $\text{cid}$; update 
            $\text{node\_to\_clust}[\cdot]$ for $c$'s vertices
        \EndFor
    \EndIf
    \ForAll{$w \in L_i$} $\text{node\_to\_clust}[w] \leftarrow \text{cid}$ 
    \EndFor
    \State \textcolor{blue}{$R_t[i]$} $\leftarrow \text{cid}$
\EndFor
\State \textbf{return} \textcolor{blue}{$R_t[\cdot]$} to host
\end{algorithmic}
\end{algorithm}

\subsubsection{Full RDS Offload}
\label{sec:full_rds}
Partial RDS leaves Phase 2 on the host, where its region-merging step remains sequential regardless of thread count. On dense graphs with large, extensively overlapping 2-hop neighborhoods, this serial bottleneck dominates the CPU's concurrent work window, eroding pipeline overlap: the CPU spends so long merging regions from the prior batch that the DPU's Phase 1 completes and sits idle. Full RDS additionally offloads Phase 2 to the DPU, applying it directly to Algorithm~\ref{alg:partial_rds}'s output without a host round trip. Algorithm~\ref{alg:full_rds} formalizes this: the DPU maintains $\text{node\_to\_clust}[\cdot]$ and, for each batch edge, recovers $L_i$ from $\text{affected}[\cdot]$ via $\text{aff\_counts}[\cdot]$ (Line 3), then either opens a new region \textcolor{blue}{(Lines 5--6)} or merges into the largest overlapping one \textcolor{blue}{(Lines 7--10)}. All edges are processed in parallel under a critical section on shared state (Line 2), with $\text{node\_to\_clust}[\cdot]$ updated for all vertices in $L_i$ and a \textcolor{blue}{region ID $R_t[i]$} assigned per edge before returning \textcolor{blue}{$R_t[\cdot]$ to the host (Lines 11--13)}. The DPU returns only a region ID per edge, substantially smaller than Partial RDS's neighborhood array, and the DPU's memory locality over $\text{affected}[\cdot]$ already resident from Phase 1 favors this co-location. Phase 3 of \textcolor{blue}{batch $t-1$} now overlaps with Phases 1--2 of \textcolor{blue}{batch $t$,} with the CPU's reduced workload better balanced against DPU processing time.

\subsubsection{Full Pipeline Offload}
\label{sec:full_pipeline}

\begin{wrapfigure}{l}{0.52\columnwidth}\centering
\centering
\includegraphics[width=\linewidth]{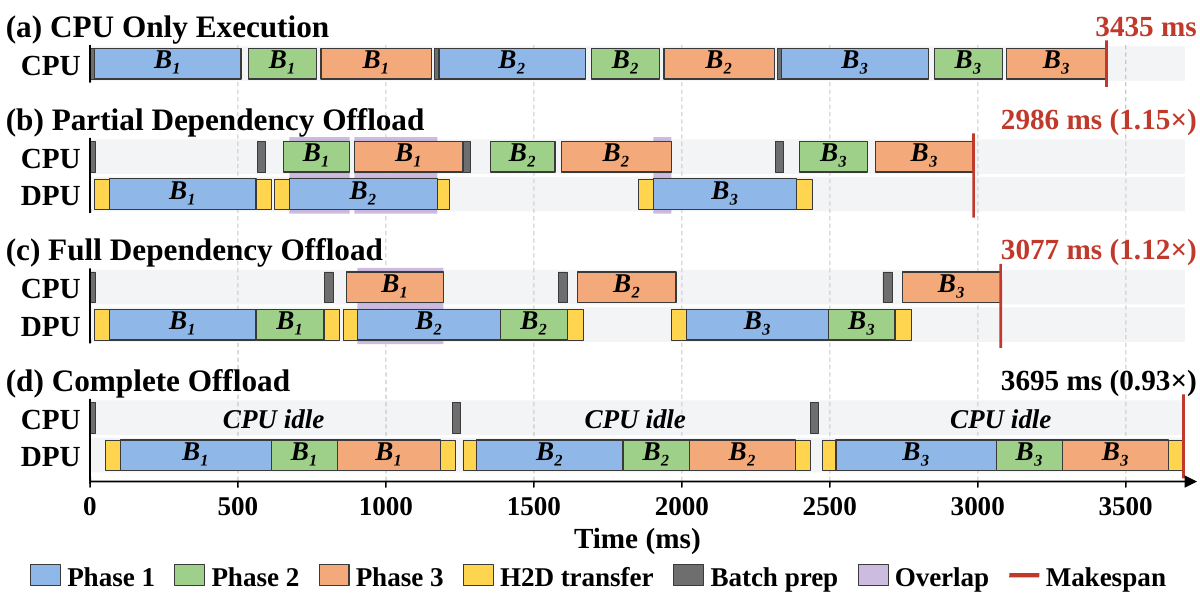}
\caption{Pipeline execution timeline across \pyr's offloading configurations on soc-LiveJournal running \m\ at batch size $100K$.}
\label{fig:pipeline_timeline}
\end{wrapfigure}

Full Pipeline Offload runs Algorithm~\ref{alg:maintenance} in its entirety on the DPU, which assumes sole ownership of $\hat{G}$ and $\hat{S}$. Since the DPU never needs a replica synchronized from the host, the bidirectional synchronization required by Partial and Full RDS disappears entirely, collapsing the pipeline from three stages to two.

This configuration appears strictly preferable on paper, but Figure~\ref{fig:pipeline_timeline} shows why it is not in practice: in panel (c), Full RDS keeps the host's Phase 3 overlapping with the DPU's \textcolor{blue}{Phases 1--2} for the following batch, so the CPU remains productively occupied throughout, whereas in panel (d), Full Pipeline Offload executes \textcolor{blue}{Phases 1--2} and Phase 3 \emph{sequentially on the same device}, reintroducing, at a smaller scale and on weaker cores, the inter-phase sequentiality that motivated offloading in the first place. \textcolor{blue}{Worse,} the host is left idle for the majority of each batch period, precisely the CPU underutilization problem identified as objective \circled{3} in Section~\ref{sec:intro}. Full Pipeline Offload therefore trades one structural limitation (host-side synchronization and inter-phase stalls) for another (DPU-side sequentiality and host idleness), rather than eliminating the underlying challenge; we quantify this trade-off empirically in Section~\ref{sec:eval}.

\begin{figure}[htbp]
\centering
\includegraphics[width=0.8\linewidth]{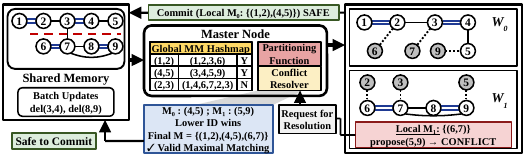}
\caption{Distributed multi-node \pyr\ architecture.}
\label{fig:dist_pyr}
\end{figure}

\subsection{Distributed Multi-Node \pyr}
\label{sec:distributed}

Graphs whose size exceeds single-node memory capacity require partitioning the maintenance pipeline itself across multiple compute (worker) nodes. We present \pyr's distributed architecture, illustrated in Figure~\ref{fig:dist_pyr}, which extends the single-node pipeline to a master-worker design: one master CPU process coordinates $K$ worker nodes $\mathcal{W} = \{W_0, \ldots, W_{K-1}\}$, each pairing a host CPU with its own DPU to run \pyr's offloading configurations locally. At initialization, the master CPU partitions $G$ into $K$ balanced subgraphs using METIS~\cite{metis} and constructs a Partition Function $\Pi: V \to \{0,\ldots, K-1\}$, a compact bitmap mapping every vertex to its owning worker; incoming batch updates are routed by querying $\Pi(u)$ and $\Pi(v)$ for each edge $(u,v) \in \Delta$ and dispatching directly to the owning worker. The master then identifies boundary vertices, those with an incident edge crossing a partition boundary, and replicates each within $k$ hops as a read-only ghost in every adjacent partition, requiring it for correctness, with $k=2$ for \m, \mm, and \gc\ as established in Section~\ref{sec:baseline}. For every vertex, owned or ghost, each worker $W_i$ maintains a persistent local structure we term \textbf{P-Store}, detailed in Section~\ref{sec:pstore}, which provides sufficient context to execute \textcolor{blue}{phases} locally over both owned and ghost vertices.

\begin{figure}[h]
\centering
\includegraphics[width=0.75\linewidth]{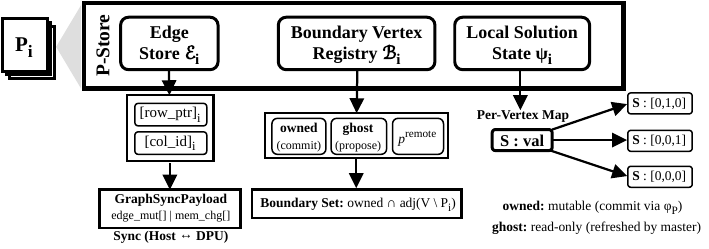}
\caption{P-Store held by each worker's CPU-DPU pair.}
\label{fig:p-store}
\end{figure}

\subsubsection{P-Store: Partition-local State}
\label{sec:pstore}
Each partition maintains an in-memory data structure called \textbf{P-Store}, as illustrated in Figure~\ref{fig:p-store}. P-Store comprises three tightly integrated components: (i) an \emph{Edge Store} $\mathcal{E}_i$, holding the partition's owned edges together with its $k$-hop ghost halo, mirrored identically on the host and the DPU, and also carrying the GraphSyncPayload, edge mutations and membership changes, used to keep the host and DPU replicas consistent across batches and piggybacked on the next dispatch, so the authoritative host copy leads the DPU copy by at most one batch; (ii) a \emph{Boundary Vertex Registry} $\mathcal{B}_i$, marking each vertex as owned or ghost, where the boundary set is given by $\text{Boundary}_i = V_i^{\text{owned}} \cap \text{adj}(V \setminus P_i)$, and recording, for each ghost entry, the remote partition holding authoritative state; and (iii) a \emph{Local Solution State} $\psi_i$, mapping each owned vertex $v$ to its current contribution to the global solution $S$, computed by $\phi_P$ in Algorithm~\ref{alg:maintenance}: a Boolean inclusion flag for \m, a matched partner (or null) for \mm, and an assigned color for \gc. All three components of P-Store reside entirely in the partition's working memory, on both the host and the DPU, enabling \textcolor{blue}{phases} to execute purely from local state without requiring cross-node communication. P-Store is updated eagerly as each batch is processed: structural changes from pre-processing are applied to $\mathcal{E}_i$, neighborhood and region results from \textcolor{blue}{Phases 1--2} are computed directly over $\mathcal{E}_i$, which the DPU updates from \textcolor{blue}{$\Delta_t$} itself so that this lag never reaches these read-only phases, and Phase 3 commits writes only to $\psi_i$ entries the partition owns, consulting $\mathcal{B}_i$ to defer any update touching a ghost vertex to the master: owned vertices are mutable and committed directly via $\phi_P$, while ghost vertices remain read-only until refreshed by the master.

The size of $\psi_i$ scales with the number of vertices owned by the partition, while $\mathcal{E}_i$'s size scales with the owned edge count plus the ghost halo. Since the halo radius is fixed at $k=2$ for \m, \mm, and \gc\ (Section~\ref{sec:baseline}), the halo's contribution to $\mathcal{E}_i$ remains bounded regardless of batch size, growing only with the degree distribution along partition boundaries. P-Store's memory footprint is therefore given by $S_{\text{P-Store}} = c_1 \cdot |V_i| + c_2 \cdot (|E_i| + |E_{i}^{\text{ghost}}|)$, where $|V_i|$ and $|E_i|$ are the partition's owned vertex and edge counts, $|E_i^{\text{ghost}}|$ is the ghost halo edge count, and $c_1, c_2$ are fixed per-entry costs for $\psi_i$ and $\mathcal{E}_i$ respectively.

\subsubsection{Graph Synchronization Protocol}
\label{sec:boundary_conflicts}
To avoid global synchronization, \pyr\ does not serialize updates across workers. Instead, it enforces update ordering implicitly through exclusive vertex ownership, where each owned vertex can only be committed by its owning worker. As a result, updates affecting disjoint, non-boundary vertices execute concurrently across workers without coordination. However, when an update would modify a vertex replicated across partitions, both workers holding a copy detect this against their Boundary Vertex Registry $\mathcal{B}_i$ in P-Store but withhold the commit rather than applying it locally; instead, each forwards the candidate vertex and its proposed membership change to the master as a proposal for resolution. This ensures consistency across replicated vertices while allowing independent processing for non-boundary updates.

We illustrate this in Figure~\ref{fig:dist_pyr} using \textcolor{blue}{an} \mm\ example with matching $M = \{(1,2),(3,4),(6,7),(8,9)\}$, where $W_0$ owns $\{1,2,3,4,5\}$ and $W_1$ owns $\{6,7,8,9\}$ with vertex $5$ as a ghost in $W_1$. A batch deletes $(3,4)$ and $(8,9)$ simultaneously: $W_0$ identifies $(4,5)$ as a rematch candidate but withholds it since vertex $5$ is a boundary vertex, while $W_1$ safely commits $(6,7)$ locally but withholds $(5,9)$ for the same reason. The master receives both proposals contesting vertex $5$, resolves by a tie-breaking heuristic \textcolor{blue}{(here, the lower partition ID wins)}, accepts $W_0$'s proposal $(4,5)$, and notifies both workers, yielding the globally valid matching $M = \{(1,2),(4,5),(6,7)\}$. This invariant, that every boundary vertex is committed only after master resolution, ensures \pyr\ always produces a \textcolor{blue}{valid solution} under distributed execution.

\subsection{Implementation Details}
\label{sec:implementation}
\pyr's host pipeline is implemented in C++17 with OpenMP (\texttt{-O3 -fopenmp}); the DPU server is implemented in C and cross-compiled with GCC (\texttt{-O2}) for the BlueField-2's ARM Cortex-A72 target. Host-DPU \textcolor{blue}{communication uses} raw TCP sockets with \texttt{TCP\_NODELAY} and 4\,MB send/receive buffers, using \texttt{send\_all}/\texttt{recv\_all} wrappers that handle partial reads/writes and terminate on connection loss. Sessions open with a graph initialization message carrying vertex count, edge count, offset array, neighbor array, and initial solution membership, and close with a \texttt{0xFFFFFFFF} sentinel. The DPU's graph replica uses a contiguous neighbor pool: a single large allocation holds all neighbor data with per-vertex pointers into the pool, falling back to heap-backed buffers on insertion overflow to minimize fragmentation on the DPU's 16\,GB DDR4. The versioned visited array \texttt{vis\_ver[\,]} used in Phase 1 avoids clearing between edges within the same batch: a monotonically increasing counter \texttt{cur\_ver} marks each visited vertex, and a vertex is considered affected if and only if \texttt{vis\_ver[v] == cur\_ver}, achieving $O(1)$ amortized reset without materializing the per-edge sets that occupy 17.9\,GB on the host (Section~\ref{sec:baseline}). Adjacency classification (insertion vs.\ deletion) is performed on the DPU via binary search over sorted neighbor lists, so the host forwards raw edge pairs rather than pre-labeled updates.

The pipeline overlap follows a priming-then-overlap pattern shown in Listing~\ref{lst:pipeline}: the first batch executes sequentially to populate DPU state, after which a \texttt{std::thread} handles DPU I/O concurrently with the main thread executing \texttt{property\_update} on the prior batch's race-dependency groups. Pending state is rotated via \texttt{std::swap} so that each batch's synchronization payload is piggybacked onto the next dispatch without an extra round trip, adding 8\,B per edge outbound and 4\,B returned under Full RDS. In the distributed setting, we use MPI for inter-node communication between the master and workers: the master distributes partitions and ghost halos via \texttt{MPI\_Scatterv} at initialization, routes batch edges to owning workers via \texttt{MPI\_Send}/\texttt{MPI\_Recv}, collects boundary proposals after Phase 3 via \textcolor{blue}{\texttt{MPI\_Gatherv}}, and \textcolor{blue}{distributes} corrections and ghost refreshes via \texttt{MPI\_Scatterv}. Within each worker, \texttt{send\_batch} and \texttt{recv\_rd\_groups} are implemented over the raw TCP socket described above, \textcolor{blue}{independently of MPI,} chosen over RDMA, whose pinned pre-registered buffers cannot follow the per-batch size of \texttt{affected}\textcolor{blue}{;} \texttt{build\_sync\_payload} assembles edge mutations and membership changes into a compact buffer forwarded via \texttt{MPI\_Send} to keep the master's global solution state consistent. This two-level design, MPI for inter-node coordination and TCP for intra-node CPU-DPU offloading, ensures each worker's local pipeline is entirely oblivious to the distributed coordination layer above it. Capping \textcolor{blue}{\texttt{affected}} at 16M entries bounds peak DPU memory at 51\,MB on G1 to 8.1\,GB on G9 (roughly 3.6B edges fit), and the one-time replica copy (2.4 to 937.8\,ms) is recovered within the first batch.

\begin{lstlisting}[style=pyramid,
  caption={Host-side steady-state pipeline loop (Full RDS).},
  label={lst:pipeline}]
for (int i = 2; i <= num_batches; ++i) {
    std::thread dpu_thread([&]() {
        send_batch(sock, batches[i], sync_payload_prev);
        recv_rd_groups(sock, rd_groups[i]);
    });

    // Commit owned, defer ghost updates
    for (int j = 0; j < batches[i-1].size(); ++j) {
        auto [u, v] = batches[i-1][j];
        if (pstore.is_ghost(u) || pstore.is_ghost(v))
            boundary_proposals.push_back({u, v, S[u], S[v]});
        else
            property_update(G, S, u, v);
    }

    dpu_thread.join();

    // MPI: resolve boundary conflicts
    MPI_Gatherv(boundary_proposals.data(),
                boundary_proposals.size(),
                MPI_BYTE, nullptr, nullptr,
                nullptr, MPI_BYTE, 0, MPI_COMM_WORLD);
    MPI_Scatterv(corrections, recv_counts, displs,
                 MPI_BYTE, local_corrections,
                 local_count, MPI_BYTE, 0, MPI_COMM_WORLD);
    apply_corrections(S, local_corrections, local_count);
    boundary_proposals.clear();

    build_sync_payload(S, sync_payload_prev);
    std::swap(rd_groups[i], rd_groups[i-1]);
}
\end{lstlisting}

%% file: text/04-evaluation.tex
\section{Evaluation}
\label{sec:eval}

\subsection{Experimental Setup}
\label{ssec:eval-setup}

\subsubsection{System}
Experiments are conducted on a single cluster node equipped with a dual-socket Intel Xeon Gold 6326 processor (Ice Lake microarchitecture, 32 physical cores at 2.90\,GHz, 256\,GB DDR4 RAM) and an NVIDIA BlueField-2 DPU (8 ARM Cortex-A72 cores at 2.75\,GHz, 16\,GB DDR4). The host and DPU communicate over a TCP socket on the internal PCIe-backed network interface. For the distributed extension, we use a cluster of 5 nodes of the same configuration interconnected via InfiniBand: one master CPU node and 4 worker nodes, each pairing a host CPU with \textcolor{blue}{a} DPU. The cluster runs Rocky Linux 8.6\textcolor{blue}{,} and for distributed results we use Open MPI 4.1.6. All results are reported as geometric mean over 10 batches.

\pyr\ is evaluated against three state-of-the-art CPU-parallel batch-dynamic baselines, one per combinatorial problem: \textsc{DyGMIS}~\cite{nijhara2026dygmis} for \m, \textsc{PD-Match}~\cite{ghaffari2024parallel} for \mm, and \textsc{Lvcu}~\cite{khanda2022parallel} for \gc. All baselines are executed under identical hardware settings on the host CPU with 32 threads, and \pyr\ is evaluated across all three offloading configurations against each respective baseline.

\subsubsection{Datasets and Batch Generation}
We evaluate on 10 real-world graphs from the SuiteSparse Matrix Collection~\cite{tamu-mtx}, summarized in Table~\ref{tab:datasets}, spanning different classes, ranging from 1M to 170M vertices and 2.7M to 1.8B edges. All graphs are undirected and unweighted. Since dynamic graph datasets from SNAP~\cite{snapnets} are too small for stress-testing at scale, we implement our own batch generation procedure on static base graphs: for each dataset, 10\% of edges are held out as the dynamic stream while 90\% form the initial graph, with each batch containing a mix of insertions (held-out edges) and deletions (randomly sampled existing edges), yielding uniformly random batches that omit the temporal locality and bursts of real update streams. Batch size is expressed as a fraction of total edges, \textcolor{blue}{$r \in [10^{-7}, 10^{-3}]$}, where $r \cdot |E|$ gives the number of edges per batch. We report the \textcolor{blue}{geometric-mean} per-batch wall-clock time across 10 batches for each configuration.

\begin{table}[htbp]
\centering
\caption{Graphs used in evaluation~\cite{tamu-mtx}.}
\label{tab:datasets}
\small
\begin{tabular}{llrrrr}
\toprule
\textbf{ID} & \textbf{Graph} & $|V|$ & $|E|$ & $|E|/|V|$ & \textbf{Type} \\
\midrule
G1  & roadNet-CA      & 1.97M  & 2.76M  & 1.40  & Road network \\
G2  & rgg\_n\_2\_20   & 1.04M  & 6.89M  & 6.62  & Random geometric \\
G3  & great-britain   & 7.73M  & 8.16M  & 1.06  & Road (OSM) \\
G4  & germany\_osm    & 11.5M  & 12.4M  & 1.08  & Road (OSM) \\
G5  & soc-LiveJournal & 4.84M  & 68.9M  & 14.24 & Social network \\
G6  & com-Orkut       & 3.07M  & 117M   & 38.11 & Social network \\
G7  & uk-2002         & 18.5M  & 298M   & 16.11 & Web graph \\
G8  & kmer\_A2a       & 170M   & 180M   & 1.06  & Bioinformatics \\
G9  & com-Friendster  & 65.6M  & 1.81B  & 27.59 & Social network \\
G10 & arabic-2005     & 22.7M  & 639M   & 28.15 & Web graph \\
\bottomrule
\end{tabular}
\end{table}

\subsection{Offloading Configuration Selection}
\label{ssec:config-selection}

\begin{figure}[htbp]
\centering
\includegraphics[width=0.75\linewidth]{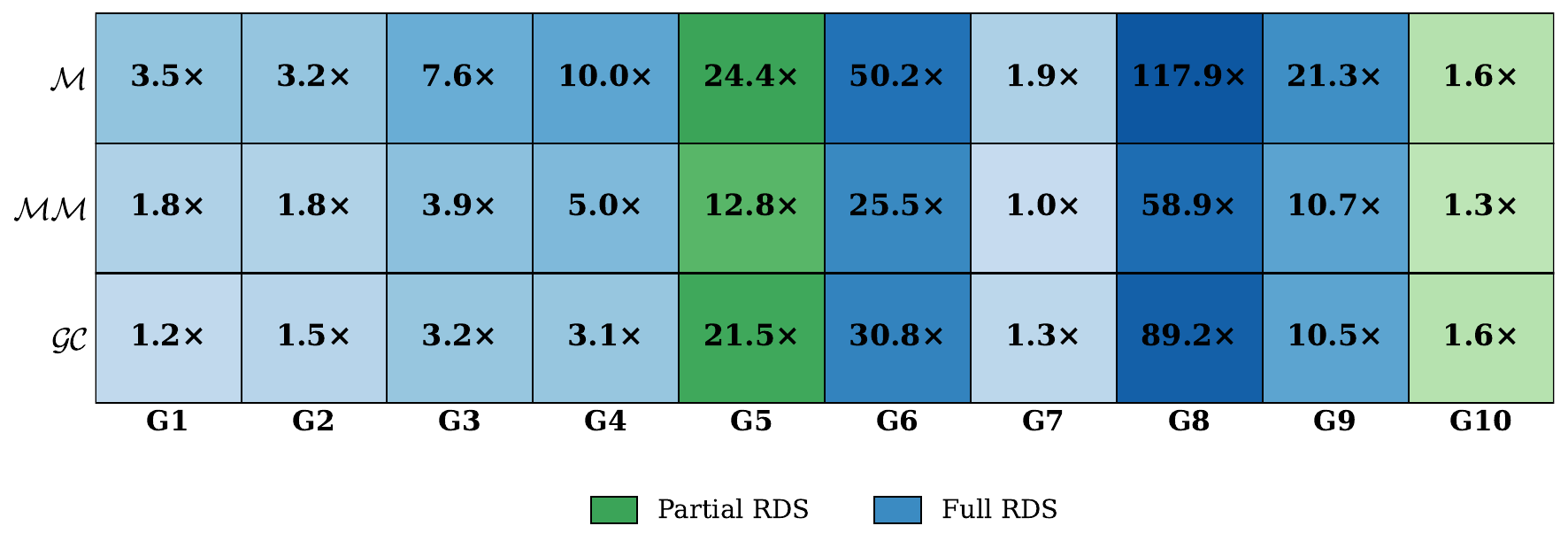}
\caption{Offloading configuration heatmap for \pyr\ across 10 graphs at batch ratio $10^{-3}$. Color intensity encodes speedup over the CPU-only baseline.}
\label{fig:heatmap}
\end{figure}

To identify which offloading configuration performs best for each graph and algorithm, we evaluate all three \pyr\ configurations against their respective CPU-only baselines across all 10 graphs at batch ratio $10^{-3}$, where DPU offloading is most differentiated. The results are summarized in the heatmap of Figure~\ref{fig:heatmap}, where color intensity encodes speedup over the CPU baseline and each cell label identifies the winning configuration.

Two consistent patterns emerge across all three algorithms. Full RDS is the dominant winner, claiming 8 out of 10 graphs for \m, \mm, and \gc\ alike: by offloading both Phase 1 and Phase 2, it eliminates the memory-volume and sequential bottlenecks identified in Section~\ref{sec:baseline}, leaving only compute-light Phase 3 on the host. This yields speedups from $1.9\times$ on G7 to $117.9\times$ on G8 for \m, \textcolor{blue}{$1.0\times$} to $58.9\times$ for \mm, and \textcolor{blue}{$1.2\times$} to $89.2\times$ for \gc. Partial RDS wins on G5 and G10 across all three algorithms ($24.4\times$ and $1.6\times$ for \m, $12.8\times$ and $1.3\times$ for \mm, $21.5\times$ and $1.6\times$ for \gc): both are \textcolor{blue}{dense, hub-heavy graphs} where high-degree hubs induce load imbalance during DPU-side clustering\textcolor{blue}{, so DPU-side Phase 2 outlasts the host's Phase 3 window}, making it preferable to retain Phase 2 on the CPU. Full Pipeline Offload never wins on any graph or algorithm, confirming that Phase 3 always belongs on the host CPU. The winning configuration is identical across all three problems, confirming that the offload boundary is governed by graph topology rather than by $\phi_P$. For problems whose violations remain local (Section~\ref{sec:prelims}) but span $k>2$ hops, Full RDS may become even more favorable, since each additional hop enlarges the neighborhoods explored in Phases 1 and 2 while Full RDS still returns only one region ID per edge, and topology may continue to govern this choice, since the degree distribution sets how quickly these neighborhoods grow.

\begin{figure}[t]
\centering
\includegraphics[width=0.8\linewidth]{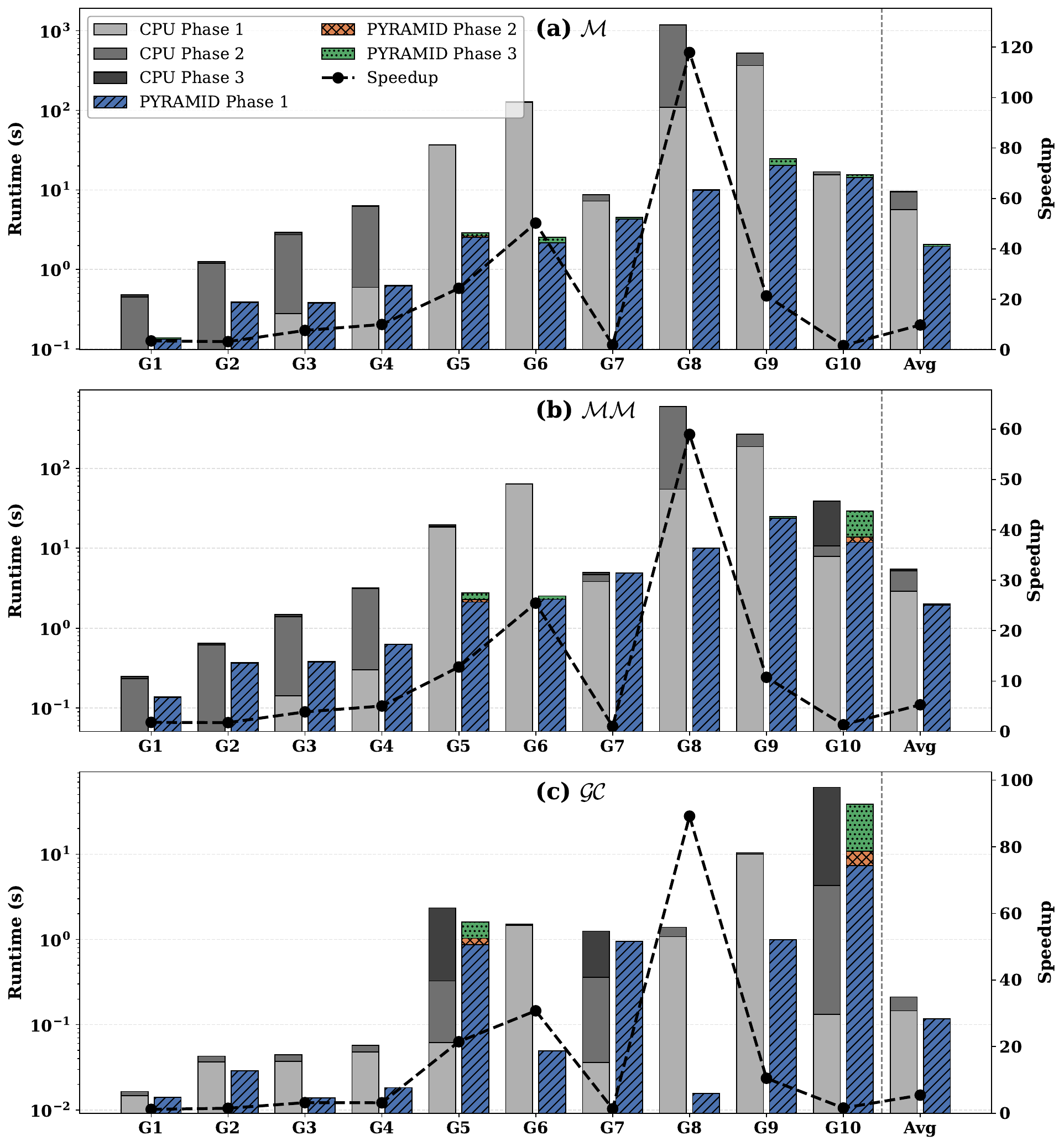}
\caption{Runtime breakdown at batch ratio $10^{-3}$ for (a) \m, (b) \mm, and (c) \gc\ on CPU baseline vs \pyr\ on the best offloading configuration on the respective graph.}
\label{fig:runtime_stacked}
\end{figure}

Figure~\ref{fig:pipeline_timeline} illustrates these regimes through pipeline execution timelines for \m\ on G5. Panel (a) confirms that the CPU-only baseline executes all three phases sequentially with no overlap. A CPU-only pipeline could overlap Phases 1--2 and Phase 3 of consecutive batches on disjoint cores, but its gain is bounded, as Phase 1 already occupies 93.75\% of host threads and the memory bus. Panel (b) shows why Partial RDS wins on G5: the DPU's Phase 1 execution time closely matches the CPU's concurrent Phase 2+3 window, achieving near-perfect pipeline balance. Panel (c) reveals why Full RDS loses on G5: offloading Phase 2 to the DPU makes DPU processing substantially longer than the CPU's remaining Phase 3 work due to clustering load imbalance, leaving the CPU idle between dispatches. Panel (d) confirms that \textcolor{blue}{Full Pipeline Offload} leaves the CPU idle for the majority of each batch period, reintroducing the underutilization problem identified as objective \circled{3} in Section~\ref{sec:intro}. Together, the panels show that the offload boundary should balance the two pipeline stages by matching DPU time to the host's remaining work, as Partial RDS does on G5 and Full RDS does on G9. Since the priming batch already executes the phases sequentially (Section~\ref{sec:implementation}), its per-phase timings could guide this choice at runtime. The winning configuration being identical across \m, \mm, and \gc\ for every graph confirms that DPU offloading of race dependency serialization generalizes across diverse combinatorial problems and graph topologies, resolving \textbf{Q3}.


\subsection{Runtime Analysis of \pyr}
\label{ssec:runtime}

We evaluate the runtime behavior of \pyr\ against the baselines (Section~\ref{ssec:eval-setup}) under identical execution settings on the host CPU with 32 threads, processing batches at ratio $10^{-3}$. Figure~\ref{fig:runtime_stacked} shows the per-batch runtime breakdown for each algorithm, with profiling to show per-phase contributions within each configuration. Across all three algorithms, \pyr\ consistently outperforms the CPU baselines while producing equally valid solutions, since every configuration applies the same $\phi_P$ over conflict-free regions as \textcolor{blue}{Algorithm~\ref{alg:maintenance}}. For \m, \pyr\ achieves an average speedup of $9.8\times$ over \textsc{DyGMIS} across all 10 graphs, peaking at $117.9\times$ on G8 where Phase 1 and Phase 2 together account for over 99\% of the CPU baseline's per-batch time. For \mm, mean speedup is $5.3\times$ over \textsc{PD-Match}, reflecting matching's more localized update semantics that produce smaller conflict regions and lighter Phase 2 cost. For \gc, mean speedup is $5.4\times$ over \textsc{Lvcu}, with \textcolor{blue}{a} peak speedup of $89.2\times$ on G8. The profiling confirms that as offload scope increases, Phase 1 and Phase 2 progressively disappear from the CPU bar, leaving Phase 3 as the sole host-side cost under Full RDS, consistent with the phase asymmetry established in Section~\ref{sec:baseline}.

Two graphs yield notably lower speedups. G7 achieves only $1.9\times$, $1.0\times$, and $1.3\times$ for \m, \mm, and \gc\ respectively, as its extreme degree skew (maximum degree 185,272 against a median of 12) gives hub-touching edges large 2-hop neighborhoods, making host-DPU transfer rather than DPU compute the dominant cost, which fully closes the overlap window for the smaller conflict regions of \mm. G10 achieves $1.6\times$, $1.3\times$, and $1.6\times$ for \m, \mm, and \gc\ respectively: as discussed in Section~\ref{ssec:config-selection}, G10's \textcolor{blue}{high-degree hubs make} Phase 2's load imbalance on the DPU's ARM cores outweigh the benefit of offloading it, limiting gains to what Phase 1 offloading alone can provide under Partial RDS. Both cases confirm that \pyr\ pays off when Phases 1 and 2 dominate the baseline and outweigh transfer cost, as on G8. This directly answers our \textbf{Q1}.

\subsection{Pipeline Study}
\label{ssec:pipeline}

\begin{wrapfigure}{r}{0.5\columnwidth}\centering
\centering
\includegraphics[width=\linewidth]{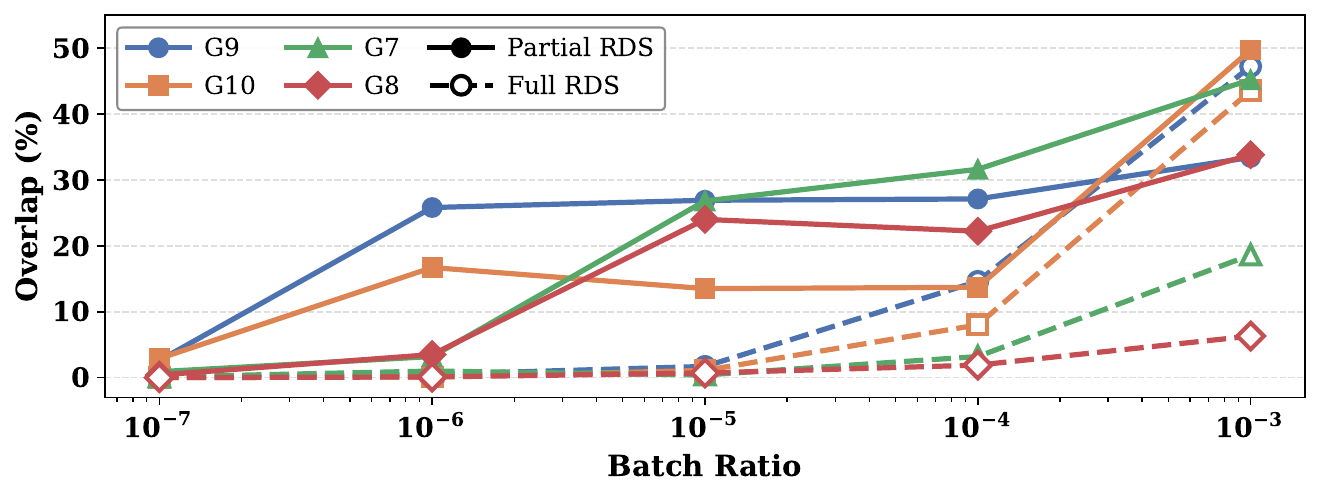}
\caption{Pipeline overlap (\%) for Partial RDS (solid) and Full RDS (dashed) across the four largest graphs (G7--G10) as batch ratio varies from $10^{-7}$ to $10^{-3}$.}
\label{fig:pipeline_overlap}
\end{wrapfigure}

We study \pyr's pipeline behavior across two dimensions: pipeline overlap across configurations and batch sizes, and host CPU utilization under progressive offloading. The overlap gain quantifies the fraction of combined DPU+CPU work hidden by concurrent execution. Figure~\ref{fig:pipeline_overlap} reports overlap across the four largest graphs (G7--G10) for Partial RDS and Full RDS as batch ratio varies from $10^{-7}$ to $10^{-3}$; the remaining graphs exhibit qualitatively similar trends and are omitted for brevity. Overlap is highest at large batch ratios and degrades sharply as batch size decreases: at $10^{-3}$, Partial RDS reaches 49.7\% on G10 and 45.2\% on G7, while at $10^{-7}$, the same graphs drop to 2.9\% and 0.9\% respectively, since fixed TCP round-trip latency dominates over increasingly small compute windows, so at such small batches offloading benefits host utilization rather than overlap. The relative advantage between configurations is topology-dependent: on G7 and G8, Partial RDS consistently outperforms Full RDS (45.2\% vs 18.6\% on G7, 33.8\% vs 6.3\% on G8) since offloading Phase 2 additionally makes the DPU the bottleneck, while on G9, Full RDS achieves higher overlap (47.2\% vs 33.4\%) because G9's dense structure makes Phase 1+2 together closely match the CPU's Phase 3 window, confirming that pipeline balance is governed by graph topology rather than by a single configuration being universally superior.

\begin{wrapfigure}{l}{0.6\columnwidth}\centering
\centering
\includegraphics[width=\linewidth]{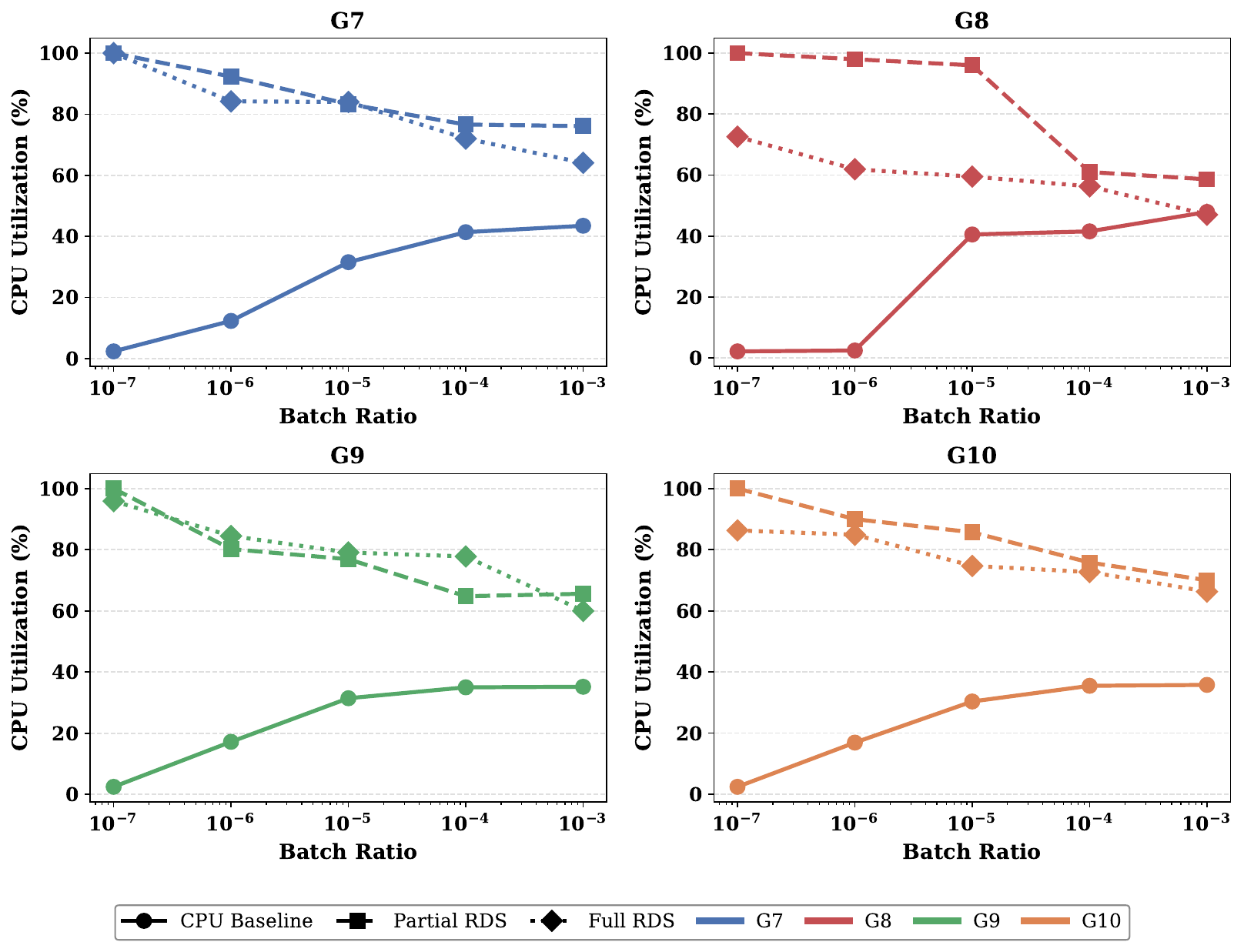}
\caption{Host CPU utilization across \pyr's offloading configurations.}
\label{fig:cpu_util}
\end{wrapfigure}

Progressive offloading systematically improves host CPU utilization by migrating memory-bound and \textcolor{blue}{sequentially bottlenecked} phases to the DPU, exposing the host exclusively to compute-oriented work. As shown in Figure~\ref{fig:cpu_util}, the CPU baseline averages only 25.4\% utilization across all batch ratios and G7--G10, dragged down by Phase 1's memory stalls and Phase 2's serial bottleneck. Partial RDS raises this to 82.5\% on average, and Full RDS to 74.2\%, both substantially higher than the baseline across all graphs and batch ratios. At small batch ratios ($10^{-7}$--$10^{-6}$), Partial RDS and Full RDS achieve near-perfect utilization of 95.1\% and 83.8\%, respectively, as the concurrent overlap window fully hides the DPU's synchronization cost. At large batch ratios ($10^{-3}$), utilization decreases to 67.6\% and 59.3\% as synchronization cost becomes visible, yet both remain substantially above the CPU baseline's 40.6\%, confirming that DPU offloading consistently improves host compute engagement with useful work rather than busy-waiting, as throughput on G6 under Full RDS rises from 8.5K to 385K updates/s at ratio $10^{-3}$. This resolves \textbf{Q2}.

\begin{figure}[h]
\centering
\includegraphics[width=\textwidth]{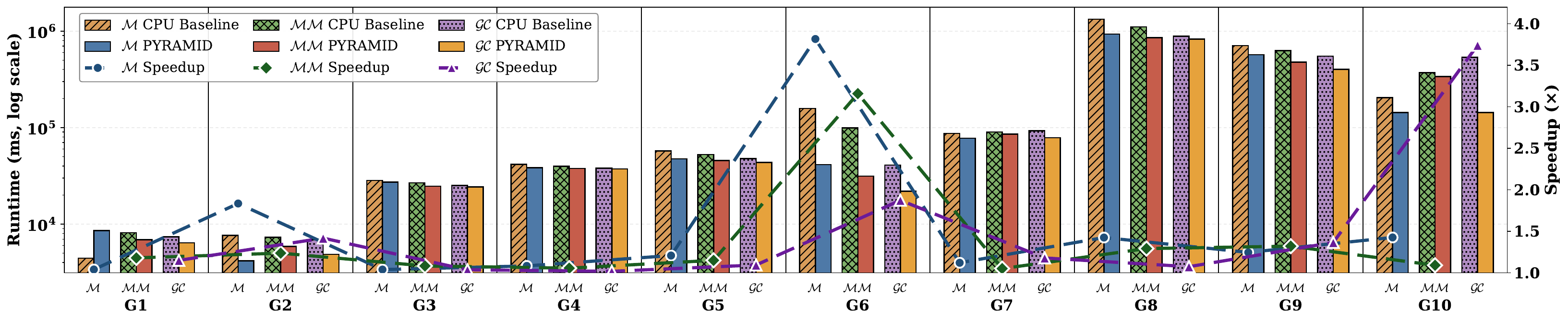}
\caption{Runtime (ms) of distributed \pyr\ versus distributed CPU-only baselines with 4 worker nodes.}
\label{fig:dist_runtime}
\end{figure}

\subsection{Distributed \pyr\ Analysis}
\label{ssec:distributed_eval}

We evaluate the distributed extension of \pyr\ across two dimensions: end-to-end runtime against distributed CPU-only baselines, and the overhead introduced by the boundary conflict resolution protocol of Section~\ref{sec:boundary_conflicts}. As shown in Figure~\ref{fig:dist_runtime}, we evaluate distributed \pyr\ against distributed CPU-only baselines (implemented using the same graph synchronization protocol to ensure identical experimental conditions). Across all three algorithms, distributed \pyr\ consistently outperforms its distributed CPU-only counterparts. For \m, \pyr\ achieves a mean speedup of $1.40\times$ over the CPU baseline across all 10 graphs, with a peak speedup of $3.82\times$ on G6 where per-node DPU offloading eliminates the dominant memory-bound bottleneck. For \mm\ and \gc, mean speedups of $1.28\times$ and $1.37\times$ are observed over distributed \textsc{PD-Match} and \textsc{Lvcu}\textcolor{blue}{,} respectively, with peak speedups of $3.16\times$ and $3.74\times$ on G6 and G10. Sparse graphs (G1--G4) show modest gains of $1.0\times$--$1.8\times$ as master-worker communication overhead and ghost halo synchronization compete with per-node compute savings on small workloads. Gains stay modest since all ten graphs fit in one node, whereas the extension targets larger graphs.

\begin{figure}[htbp]
\centering
\includegraphics[width=0.75\linewidth]{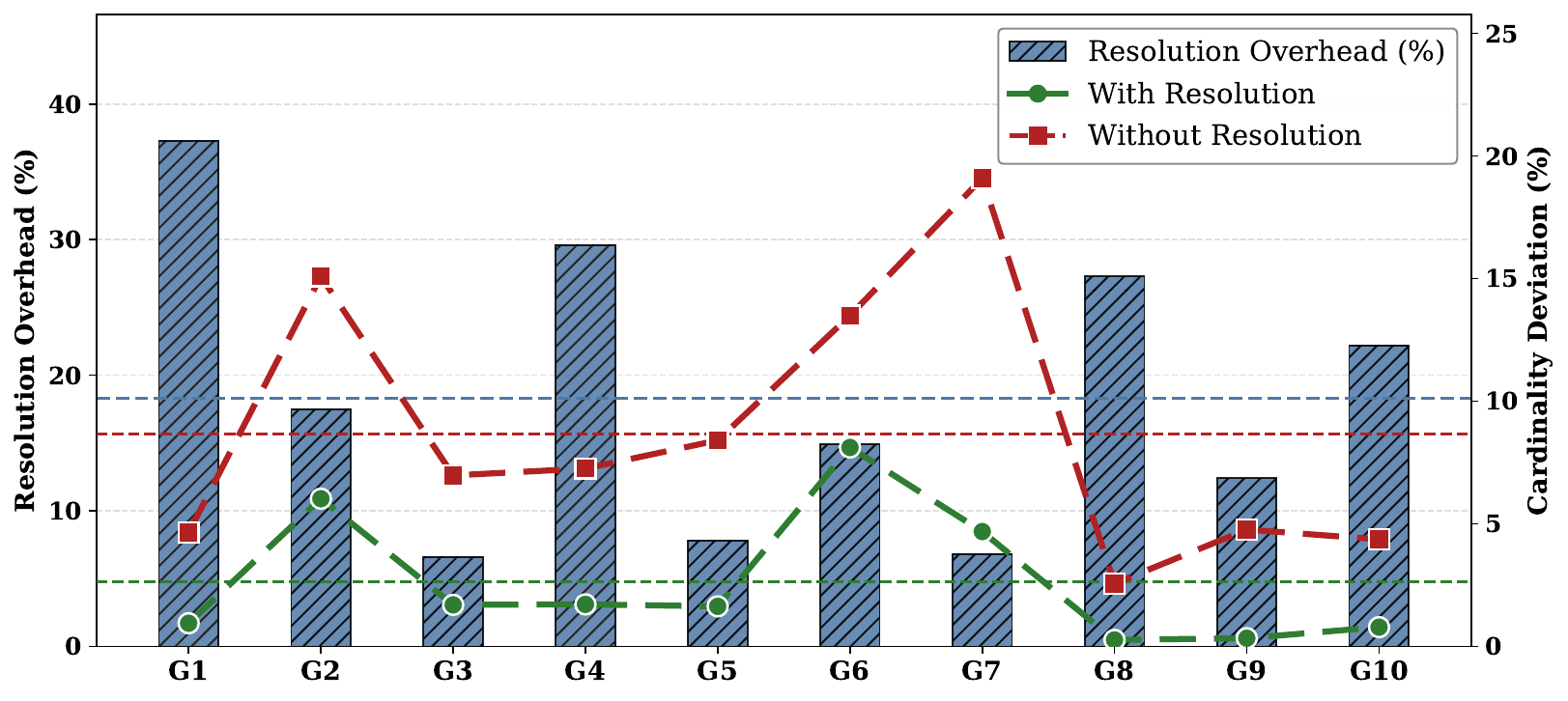}
\caption{Boundary conflict resolution ablation for \m\ across 10 graphs. Bars show the runtime overhead of resolution over no-resolution (left axis); lines show cardinality deviation from the static baseline with and without resolution (right axis).}
\label{fig:dist_ablation}
\end{figure}

To isolate the cost of \pyr's boundary conflict resolution protocol, we run distributed \pyr\ with and without resolution enabled across all 10 graphs for \m\ on 4 worker nodes, using a deterministic static \textcolor{blue}{parallel} \m\ algorithm~\cite{burtscher2018high} as the correctness reference. Figure~\ref{fig:dist_ablation} reports runtime overhead and cardinality deviation for both configurations. Without resolution, solutions deviate from the static baseline by an average of 8.66\%, reaching 19.09\% on G7, and fail independence and maximality validity checks on several graphs. With resolution enabled, deviation reduces to an average of 2.62\% with a maximum of 8.11\%, and all solutions pass validity checks. This accuracy recovery comes at a minimal cost: an average runtime overhead of just 18.3\%, with no graph exceeding 37.3\%. Similar trends are observed for \mm\ and \gc.

%% file: text/05-conclusion.tex
\section{Conclusion}
We present \pyr, a progressive DPU offloading framework for combinatorial optimization on dynamic graphs that migrates memory-bound phases to \textcolor{blue}{the} DPU, establishing a cross-device pipeline where DPU-side RDS overlaps with CPU-side property update across consecutive batches. Three progressive offloading configurations expose a principled design space of offload boundaries, revealing that the winning configuration is governed by graph topology rather than the combinatorial problem. Evaluation on real-world graphs demonstrates average speedups of $9.8\times$, $5.3\times$, and $5.4\times$ over CPU-only baselines for \m, \mm, and \gc\ respectively, with \textcolor{blue}{a} peak speedup of $117.9\times$, up to 49.7\% pipeline overlap, and host CPU utilization improving from 25.4\% to 82.5\% on average. The distributed extension composes \pyr's pipeline across multiple CPU-DPU node pairs, recovering solution quality within 2.62\% of the static baseline \textcolor{blue}{on average} while achieving \textcolor{blue}{a} speedup of up to $3.82\times$. \textcolor{blue}{In future, we plan} to evaluate \pyr\ on other DPUs, larger clusters, and real update streams, and explore adaptive offloading for \textcolor{blue}{broader applications}.

\noindent \textbf{Acknowledgments:} The work of Prajjwal Nijhara is supported by the TCS Research Scholar Program Cycle~19. We thank the anonymous reviewers for their valuable feedback, which helped improve the clarity and quality of this work.